\documentclass[conference,9pt]{IEEEtran}

\usepackage{algpseudocode}
\algtext*{EndWhile}
\algtext*{EndIf}
\algtext*{EndFor}
\algtext*{EndProcedure}
\usepackage{amsmath}
\usepackage{amssymb}
\usepackage{array}
\usepackage{algorithm}
\usepackage{bm}
\usepackage[bookmarks=false, hidelinks]{hyperref}
\usepackage[noadjust]{cite}
\usepackage{comment}
\usepackage[inline]{enumitem}
\usepackage{epsfig}
\usepackage{etoolbox}
\usepackage{fancybox}
\usepackage{float}
\usepackage{graphicx}
\usepackage{listings}
\usepackage{mathrsfs}
\usepackage{multirow}
\usepackage{multicol}
\usepackage{pifont}
\usepackage{placeins}
\usepackage{rotating}
\usepackage{setspace}
\usepackage{soul}
\usepackage[caption=false,font=footnotesize]{subfig}
\usepackage{threeparttable}
\usepackage{times}
\usepackage{url}
\usepackage{upgreek}
\usepackage{verbatim}
\usepackage{wrapfig}
\usepackage[dvipsnames]{xcolor}
\usepackage{authblk}
\usepackage[]{siunitx}
\usepackage[super]{nth}
\usepackage{tabularx}
\usepackage{supertabular}
\usepackage{tikz}
\usepackage{bbm}
\usepackage{blindtext}
\usepackage{booktabs}
\usepackage{diagbox}

\usepackage{tablefootnote}
\usepackage[font=small]{caption}

\usepackage{tikz}

\definecolor{codegreen}{rgb}{0,0.6,0}
\definecolor{codegray}{rgb}{0.5,0.5,0.5}
\definecolor{codepurple}{rgb}{0.58,0,0.82}
\definecolor{backcolour}{rgb}{0.95,0.95,0.92}

\lstdefinestyle{mystyle}{
  backgroundcolor=\color{backcolour},   commentstyle=\color{codegreen},
  keywordstyle=\color{magenta},
  numberstyle=\tiny\color{codegray},
  stringstyle=\color{codepurple},
  basicstyle=\ttfamily\footnotesize,
  breakatwhitespace=false,         
  breaklines=true,                 
  captionpos=b,                    
  keepspaces=true,                 
  numbers=left,                    
  numbersep=5pt,                  
  showspaces=false,                
  showstringspaces=false,
  showtabs=false,                  
  tabsize=2
}
\usepackage{colortbl}
\usepackage{dcolumn}

\definecolor{greenDeep}{RGB}{0,170,0}
\definecolor{greenSlightDeep}{RGB}{0,205,0}
\definecolor{greenShallow}{RGB}{0,255,0}
\definecolor{greenShallower}{RGB}{160,255,0}
\definecolor{orangeShallow}{RGB}{255,190,0}
\definecolor{orangeDeep}{RGB}{255,80,0}
\definecolor{orangeDeeper}{RGB}{255,40,0}
\definecolor{redDeep}{RGB}{255,0,0}

\definecolor{redLight}{RGB}{255,128,114}

\def\zz#1{%
\ifdim#1pt>4.9pt\cellcolor{greenDeep}\else
\ifdim#1pt>3.9pt\cellcolor{greenSlightDeep}\else
\ifdim#1pt>2.9pt\cellcolor{greenShallower}\else
\ifdim#1pt>2.9pt\cellcolor{yellow}\else
\ifdim#1pt>1.9pt\cellcolor{orangeShallow}\else
\ifdim#1pt>1.9pt\cellcolor{orange}\else
\ifdim#1pt>0.9pt\cellcolor{orange}\else
\ifdim#1pt>0.9pt\cellcolor{orangeDeep}\else
\cellcolor{orangeDeep}\fi\fi\fi\fi\fi\fi\fi\fi
#1}

\graphicspath{{./_fig/}}

\makeatletter
\renewcommand\footnoterule{%
  \kern-3\p@
  \hrule\@width0.4\columnwidth
  \kern2.6\p@}
  \makeatother

\definecolor{ours}{RGB}{226,239,218}

\usepackage[hang,flushmargin]{footmisc}

\begin{document}

\title{ThermoAgent: Multimodal LLM-Guided 3D Floorplanning with Distilled Thermal Strategies}

% \author[1]{}
\author[]{\fontsize{12}{12}\selectfont
Yao Lu\textsuperscript{1},
Shang Liu\textsuperscript{1},
Qijun Zhang\textsuperscript{1},
Wenkai Li\textsuperscript{1},
Bing Li\textsuperscript{2},
Darong Huang\textsuperscript{3},
Zhiyao Xie\textsuperscript{1*}
\vspace{-6pt}}

\affil[]{\fontsize{10}{10}\selectfont
\textsuperscript{1}Hong Kong University of Science and Technology\\
\textsuperscript{2}Institute of Microelectronics, Chinese Academy of Sciences\\
\textsuperscript{3}The University of Hong Kong
\vspace{-7pt}}

% \affil[]{eezhiyao@ust.hk\vspace{-10pt}}

\maketitle

\begingroup\renewcommand\thefootnote{$*$}
\footnotetext{Corresponding Author}
\endgroup

\begin{abstract}
Thermal-aware floorplanning is a key step to mitigate hotspots in three-dimensional integrated circuits (3D ICs), where vertically stacked dies make heat removal difficult. Existing thermal-aware floorplanners reduce the simulated temperature field to one or a few scalar values, or replace simulation with thermal proxies. Their moves are therefore blind to the cause of a hotspot. The search spends many simulations on ineffective moves and can become trapped in local optima, and the experience gained during search cannot be reused. In this work, we propose ThermoAgent, a multimodal large language model (MLLM)-guided framework for thermal-aware 3D floorplanning that uses the full spatial temperature field to decide each move. ThermoAgent contains three components: 1) a spatial thermal observation that presents aligned floorplan, power, and temperature maps with exact block measurements to the MLLM, 2) a diagnosis-guided exploration loop in which the MLLM proposes targeted moves and the thermal simulator verifies each move, and 3) distilled thermal strategies that turn verified search outcomes into reusable natural-language design knowledge. On 155 3D IC designs from seven system configurations, ThermoAgent outperforms all baselines in both thermal score and peak temperature on every configuration, with only 30 simulations instead of the 300 used by simulated annealing (SA). ThermoAgent is also up to 9.2$\times$ faster than SA in end-to-end wall-clock time. \looseness=-1
\end{abstract}
\section{Introduction}
\label{sec:intro}

Three-dimensional integrated circuits (3D ICs) improve integration density and shorten global interconnects by stacking active dies vertically~\cite{patti2006three}. Vertical stacking also makes heat removal harder. Heat generated in inner tiers must cross multiple material layers before reaching the heat sink, and power dissipated on adjacent tiers adds to local heat accumulation. Thermal management has therefore become a major concern in 3D integration. Compact thermal models such as HotSpot~\cite{huang2006hotspot} and 3D-ICE~\cite{sridhar2010ice,sridhar2014ice} can evaluate detailed temperature fields early in the design flow.

Floorplanning is the earliest design stage that can fix this thermal problem at low cost. At this stage, blocks can still be moved, rotated, reshaped, or reassigned across tiers. These changes directly decide where power is dissipated and how heat flows to the sink. Prior thermal-aware floorplanners differ mainly in how they obtain thermal feedback during search. Simulation-driven methods, such as Cong et al.~\cite{cong2004thermal} and MOGASA~\cite{shanthi2025multi}, evaluate each candidate with a compact thermal model and add the peak temperature to the annealing or genetic cost. To reduce this evaluation cost, approximation-driven methods replace simulation with approximate thermal models~\cite{xiao2010fixed,xu2017fast}, a power-blurring thermal map in TAMT~\cite{lin2021thermal}, or layer-averaged power density in BOCGA~\cite{meitei2023fast}. For 2.5D chiplet placement, TACPAs~\cite{zhang2025fast} predicts the peak temperature with a learned surrogate, and RLPlanner~\cite{duan2024rlplanner} trains a placement policy with a temperature term in its reward. TABLE~\ref{tab:prior_work} summarizes these methods.

\begin{figure}[!t]
    \centering
   
    \includegraphics[width=1\linewidth]{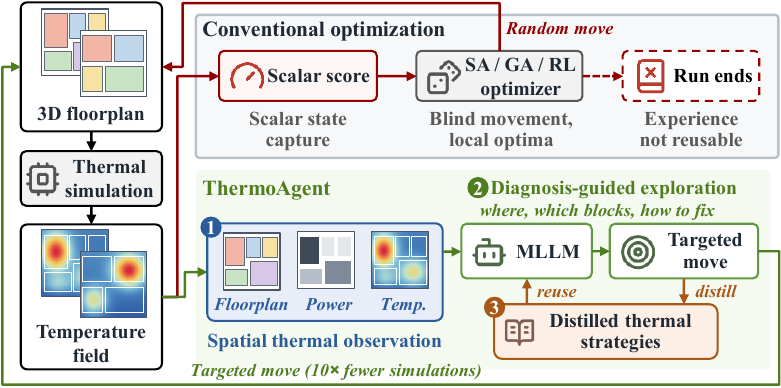}
    \caption{Overview of ThermoAgent. Conventional thermal-aware floorplanners reduce the simulated temperature field to a scalar score, move blocks blindly, and discard what they learn after each run. ThermoAgent lets a multimodal LLM read the aligned floorplan, power, and temperature maps, propose a targeted move that the simulator then verifies, and distill verified outcomes into reusable thermal strategies.}
    \vspace{-0.2in}
    \label{fig:intro_overview}
\end{figure}

However, all these methods make limited use of the thermal evaluation. A thermal simulator returns one temperature for every grid cell of every tier. In our benchmarks, these temperatures amount to tens to hundreds of thousands of values per candidate. Prior methods either keep only one or a few of these values, or never compute them. This under-utilization causes three limitations, one at each part of an optimization step: capturing the current thermal state, moving the blocks, and learning from the outcomes.

\textbf{1) Fail to capture fine-grained thermal information:} Floorplans with different thermal problems can receive the same score. A single overheated block and a broad hot region may share one peak temperature, and so may crowded neighbors on one tier and high-power blocks stacked across tiers. The optimizer cannot tell these cases apart. Proxies lose even more information. A layer-averaged power density~\cite{meitei2023fast} cannot capture a localized hotspot inside one tier. The approximate map in TAMT~\cite{lin2021thermal} couples only adjacent tiers and enters a fixed uniformity penalty, so it cannot decide whether a hotspot calls for a cross-tier move.
\textbf{2) Fail to address the root cause:} The score only decides whether a move is accepted. The move itself comes from random perturbation in SA and genetic algorithms~\cite{cong2004thermal,meitei2023fast,shanthi2025multi}, or from the RL policy of RLPlanner~\cite{duan2024rlplanner} trained on a scalar reward. Most simulations are thus spent on moves that do not address the actual hotspot, and the search needs hundreds of simulations per design. Such stochastic search can also become trapped in local optima~\cite{wu2026chico}. Thermal surrogates~\cite{zhang2025fast} reduce this cost but give up simulation accuracy.
\textbf{3) Fail to accumulate interpretable knowledge:} SA and genetic methods~\cite{cong2004thermal,meitei2023fast,shanthi2025multi} keep no record of which moves helped and why~\cite{wu2026chico}, so this knowledge is discarded when a run ends. RLPlanner~\cite{duan2024rlplanner} retains such knowledge in its policy network, but designers cannot interpret it.

In this work, we present \textbf{ThermoAgent}, a multimodal large language model (MLLM)-guided framework for thermal-aware 3D floorplanning that addresses all three limitations. Fig.~\ref{fig:intro_overview} contrasts ThermoAgent with conventional floorplanners. In each step, ThermoAgent simulates the current floorplan, presents the result to the MLLM as aligned views, lets the MLLM diagnose the thermal problem and propose a move, and verifies the move with deterministic checks and simulation. Verified outcomes are periodically distilled into strategies that guide later steps. This flow builds on the ability of recent MLLMs to read spatial maps together with structured data and to reason about them. ThermoAgent turns this ability into three techniques, one for each limitation above. \ding{182} \textbf{Spatial thermal observation.} For each candidate, ThermoAgent renders aligned floorplan, power-density, and per-tier temperature maps in a shared coordinate system, and attaches exact per-block measurements. The images carry spatial structure and the table carries numerical precision, so the MLLM never reads temperatures from colors. \ding{183} \textbf{Diagnosis-guided exploration.} The MLLM diagnoses the cause of a thermal problem from these views and proposes a targeted move with an explicit rationale. Since every move is verified, physical correctness never depends on the MLLM. \ding{184} \textbf{Distilled thermal strategies.} Each strategy is written in natural language and records a thermal condition, the involved blocks or tiers, the inferred mechanism, and the design response, together with the simulator evidence behind it. The strategies are revised as new evidence arrives and guide later moves. ThermoAgent produces two outputs: an optimized floorplan and an inspectable record of the thermal knowledge.

\begin{table}[!t]
\centering

\resizebox{\linewidth}{!}{
    \renewcommand{\arraystretch}{0.82}
\begin{tabular}{c||c|c|c|c|c}
\toprule
\multirow{2}{*}{\textbf{Method}} & \multicolumn{3}{c|}{\textbf{Use of Thermal Evaluation}} & \multicolumn{2}{c}{\textbf{Evaluation Setting}} \\
\cmidrule(lr){2-4} \cmidrule(lr){5-6}
 & \textbf{Feedback} & \textbf{\begin{tabular}[c]{@{}c@{}}Diagnosis-\\ Guided Move\end{tabular}} & \textbf{\begin{tabular}[c]{@{}c@{}}Explicit\\ Knowledge\end{tabular}} & \textbf{Block Power} & \textbf{\begin{tabular}[c]{@{}c@{}}Thermal\\ Metrics\end{tabular}} \\
\midrule\midrule
Cong et al.~\cite{cong2004thermal} & Scalar & \ding{55} & \ding{55} & Random & Peak \\
TAMT$^\star$~\cite{lin2021thermal} & Approx.\ map & \ding{55} & \ding{55} & N/A & Peak, Unif. \\
BOCGA$^\dagger$~\cite{meitei2023fast} & Proxy & \ding{55} & \ding{55} & GSRC power & Peak \\
MOGASA~\cite{shanthi2025multi} & Scalar & \ding{55} & \ding{55} & Random & Peak or Avg. \\
TACPAs$^\ddagger$~\cite{zhang2025fast} & Scalar & \ding{55} & \ding{55} & System-based & Peak \\
RLPlanner$^\ddagger$~\cite{duan2024rlplanner} & Scalar & \ding{55} & \ding{55} & Mixed & Peak \\
\midrule
\rowcolor[HTML]{C6EFCE}
\textbf{ThermoAgent} & \textbf{Spatial field} & \textbf{\ding{51}} & \textbf{\ding{51}} & \textbf{System-based} & \textbf{\begin{tabular}[c]{@{}c@{}}Peak, Unif.,\\ Area\end{tabular}} \\
\bottomrule
\end{tabular}
}
\begin{tablenotes}
\scriptsize
   \item $^\star$ TAMT~\cite{lin2021thermal} uses a power-blurring map that couples only \textbf{adjacent tiers}, as a temperature-uniformity penalty \textbf{after tier assignment}. Its block power is not specified.
   \item $^\dagger$ BOCGA~\cite{meitei2023fast} optimizes the maximum average layer power density \textbf{without thermal simulation}, using the GSRC power values released by Cong et al.~\cite{cong2004thermal}.
   \item $^\ddagger$ TACPAs~\cite{zhang2025fast} and RLPlanner~\cite{duan2024rlplanner} target \textbf{2.5D chiplet placement} without tier assignment.
   \item \textbf{Thermal Metrics:} peak temperature (Peak), average temperature (Avg.), temperature non-uniformity (Unif.), and hotspot area (Area).
\end{tablenotes}
\vspace{-0.06in}
\caption{Comparison of thermal-aware floorplanning methods. ThermoAgent is the only method that uses the simulated spatial temperature field to decide each move, and it is evaluated with realistic power and a richer set of thermal metrics.}
\vspace{-0.2in}
\label{tab:prior_work}
\end{table}

The full spatial temperature field provides what a scalar score cannot. Read together with the floorplan and the power map, the field answers three questions that together decide how the next move is made. \textbf{(1) Where is the problem?} The field shows the location and extent of each hotspot, which decides the target region. A narrow peak calls for moving one block, while a broad hot region calls for spreading a group of blocks. \textbf{(2) Which blocks cause it?} Heat may come from crowded neighbors on the same tier or from high-power blocks stacked across tiers. The field shows which blocks are involved, which decides the target blocks. \textbf{(3) How should it be fixed?} There are two different causes of a hotspot: the high power density of the block itself, or insufficient heat dissipation. We distinguish the two causes by comparing power with temperature. This comparison decides whether to reshape the block or move it across tiers. The MLLM reads the aligned maps directly and turns the three answers into a targeted move. Exact temperatures and design legality are still left to the simulator and deterministic checks.

The main contributions of this work are summarized as follows:
\begin{itemize}
  \item \textbf{ThermoAgent} is, to the best of our knowledge, the first thermal-aware 3D floorplanning framework that uses the full spatial temperature field to decide each move. Prior methods instead rely on a scalar score, a proxy, or an approximate thermal map.
  \item We propose \textbf{diagnosis-guided exploration}, in which an MLLM reads aligned floorplan, power, and temperature maps to propose targeted moves. Deterministic checks and the simulator keep every move valid and verified.
  \item We introduce \textbf{distilled thermal strategies}, which turn verified search outcomes into natural-language design knowledge. This knowledge is updated during search and can be reused as initial hypotheses on new designs.
  \item We evaluate ThermoAgent on \textbf{155 3D IC designs from seven system configurations}. ThermoAgent outperforms all baselines in both thermal score and peak temperature on every configuration, with only 30 simulations, while the baselines use up to 300. ThermoAgent is also up to 9.2$\times$ faster than the baseline in end-to-end wall-clock time.
\end{itemize}
\section{Problem Formulation}
\label{sec:problem}

We formulate thermal-aware 3D floorplanning as a constrained search under a fixed budget of thermal simulations. This section defines the design inputs, the floorplan transformations that span the design space, the validity constraints, the thermal evaluation, and the simulation budget.

\textbf{3D IC stack and floorplan.} A design contains multiple tiers organized into one or more die stacks in a package, and $N$ functional blocks $b_1,\ldots,b_N$. Each block $b_i$ has a fixed power $P_i$ and area $A_i$, and is either a hard block or a soft block with a changeable aspect ratio. Blocks are connected by a communication graph $G$. The stack geometry, materials, and cooling conditions are fixed. A floorplan is denoted as $X=\{(x_i,y_i,z_i,\theta_i,s_i)\}_{i=1}^{N}$, where $(x_i,y_i)$, $z_i$, $\theta_i$, and $s_i$ are the location, tier, orientation, and shape of $b_i$. The initial floorplan is $X_0$.

\textbf{Floorplan transformations.} The design space is defined by four transformations:
\textbf{1) Translation} moves $b_i$ within its tier and changes $(x_i,y_i)$. \textbf{2) Rotation} rotates $b_i$ by $90^\circ$ and changes $\theta_i$. \textbf{3) Reshaping} changes the aspect ratio of a soft block at fixed area $A_i$ and updates $s_i$. \textbf{4) Cross-tier move} reassigns $b_i$ to another tier of its own die stack and changes $z_i$. The blocks, their power and area, $G$, and the number of tiers never change.

\textbf{Validity constraints.} A candidate floorplan $X$ is valid only if 1) blocks on the same tier do not overlap, 2) each block stays inside its die outline and die stack, and 3) the interconnect cost satisfies $W(X)\le(1+\epsilon)\,W(X_0)$. We bound interconnect instead of weighting it, so that the search cannot trade wirelength for temperature and are compared at the same overhead.

\begin{figure*}[!t]
    \centering
    % \vspace{-0.25in}
    \includegraphics[width=0.96\linewidth]{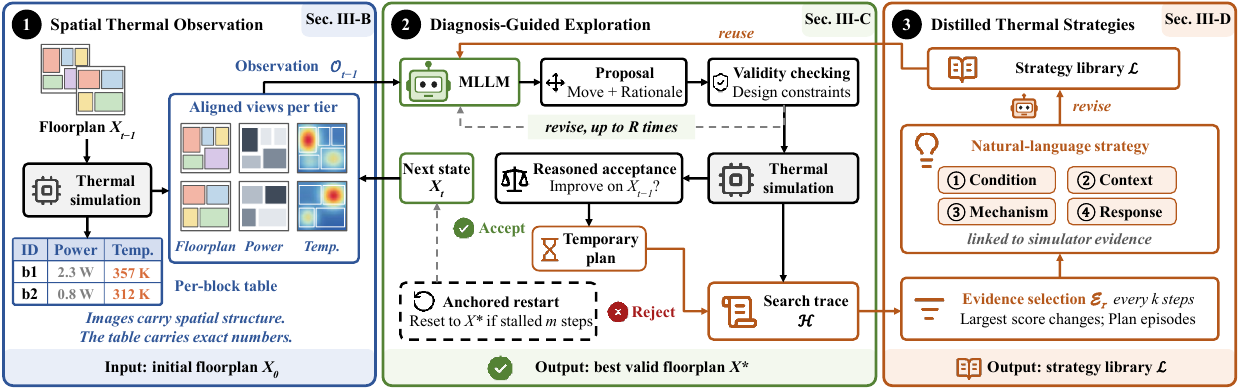}
    \vspace{-0.05in}
    \caption{Overview of ThermoAgent. Spatial thermal observation converts each simulation result into aligned floorplan, power, and temperature views. Diagnosis-guided exploration lets the MLLM propose a targeted move, which is validated, simulated, and accepted only if it improves on the current state. Verified outcomes are distilled into reusable thermal strategies for later proposals.}
    \vspace{-0.2in}
    \label{fig:method_overview}
\end{figure*}

\textbf{Thermal evaluation.} A steady-state simulation of each valid candidate returns the temperature field over all tiers. From this field we compute the peak temperature $T_{\max}(X)$ of the stack, the hotspot area ratio $r_{\mathrm{hot}}(X)$ (fraction of silicon grid cells above $T_h=T_{\mathrm{amb}}+0.9\,(T_{\max}^{(0)}-T_{\mathrm{amb}})$), and the non-uniformity $\sigma_T(X)$ (standard deviation over silicon grid cells). $T_{\mathrm{amb}}$ is the ambient temperature and the superscript $(0)$ denotes a value of $X_0$. The thermal score normalizes each metric by its initial value:
\begin{equation}
S(X)=w_1\frac{T_{\max}(X)-T_{\mathrm{amb}}}{T_{\max}^{(0)}-T_{\mathrm{amb}}}
+w_2\frac{r_{\mathrm{hot}}(X)}{r_{\mathrm{hot}}^{(0)}}
+w_3\frac{\sigma_T(X)}{\sigma_T^{(0)}},
\label{eq:score}
\end{equation}
where $w_1+w_2+w_3=1$. $S$ starts from 1 at $X_0$ and lower is better. We treat the peak temperature as a constraint and the temperature field as the objective. A floorplan $X'$ improves on $X$, denoted as $X'\succ X$, if and only if
\begin{equation}
T_{\max}(X')\le T_{\max}(X) \quad\text{and}\quad S(X')<S(X).
\label{eq:improve}
\end{equation}
The peak condition prevents a lower $S$ from hiding a higher peak temperature.

\textbf{Simulation budget and objective.} The search is bounded by $B$ thermal simulations rather than wall-clock time, because simulation is the cost shared by all methods. MLLM calls do not consume $B$. Let $\{X_1,\ldots,X_B\}$ be the valid candidates simulated within the budget. Given $X_0$ and $B$, the goal is the candidate with the lowest $S$ whose peak temperature is no higher than that of $X_0$:
\begin{equation}
X^{*}=\arg\min_{\substack{X\in\{X_1,\ldots,X_B\},\\ T_{\max}(X)\le T_{\max}^{(0)}}} S(X).
\label{eq:problem}
\end{equation}

\section{MLLM-Guided Thermal Design-Space Exploration}
\label{sec:method}

This section introduces the workflow and design of the proposed ThermoAgent framework as illustrated in Fig.~\ref{fig:method_overview}. Since ThermoAgent lets an MLLM act on the full temperature field instead of a scalar score, we develop a spatial thermal observation (in Section~\ref{sec:field_interpretation}) that presents each simulation result as aligned multimodal views, and a diagnosis-guided exploration loop (in Section~\ref{sec:explore}) in which the MLLM proposes floorplan moves and deterministic checks verify them. The verified search outcomes are further distilled into reusable thermal strategies (in Section~\ref{sec:accumulate}).

\begin{table*}[!t]
    \centering
    % \vspace{-.28in}
    \resizebox{0.98\textwidth}{!}{
    \renewcommand{\arraystretch}{0.86}
    \begin{tabular}{l|lcccccccccc}
        \toprule
        \textbf{Configuration} & \textbf{Reference Part} & \textbf{\#Blocks} & \textbf{\#Tiers$^\star$} & \textbf{\begin{tabular}[c]{@{}c@{}}Die\\ (mm)\end{tabular}} & \textbf{Utilization} & \textbf{\begin{tabular}[c]{@{}c@{}}Power\\ (W)\end{tabular}} & \textbf{\begin{tabular}[c]{@{}c@{}}Power Density\\ (W/mm$^2$)\end{tabular}} & \textbf{Topology} & \textbf{\#Nets} & \textbf{\#Stacks$^\dagger$} & \textbf{\#Designs} \\
        \midrule\midrule
        \textbf{CMP}      & Stacked-cache server CPU & 16--32  & 2--3          & 10--14  & 0.50--0.66 & 84--129  & 0.52--1.11 & Hub       & 15--31 & 1--2 & 39 \\
        \textbf{GPU}      & HBM accelerator          & 34--48  & 2--3 (+6--8)  & 20--22  & 0.52--0.55 & 171--319 & 0.35--0.68 & Bipartite & 40--75 & 1--2 & 18 \\
        \textbf{MEMSTACK} & HBM3 memory stack        & 48--120 & 9--12         & 8--11   & 0.61--0.62 & 18--28   & 0.22--0.31 & Bipartite & 12--28 & 1--2 & 10 \\
        \textbf{MOBILE}   & Mobile SoC (PoP)         & 24--30  & 2--3 (+2--3)  & 8--11   & 0.55--0.63 & 8--10    & 0.09--0.13 & Chain     & 20--26 & 1--2 & 15 \\
        \textbf{RFMIX}    & RF front end + baseband  & 18--19  & 2--3          & 3.5--6  & 0.50--0.61 & 1--6     & 0.16--0.31 & Chain     & 17--18 & 1    & 24 \\
        \textbf{SWITCH}   & Network switch ASIC      & 38--76  & 2--3          & 20--28  & 0.50--0.62 & 456--479 & 0.60--1.14 & Star-I/O  & 36--72 & 1--2 & 29 \\
        \textbf{SYSTOLIC} & Systolic accelerator     & 16--46  & 2--3 (+6--8)  & 16--18  & 0.52--0.56 & 146--250 & 0.45--0.81 & Mesh      & 18--67 & 1--2 & 20 \\
        \bottomrule
    \end{tabular}}
    \begin{tablenotes}
    \scriptsize
       \item $^\star$ Numbers in parentheses denote tiers in the accompanying memory stack.
       \item $^\dagger$ Independent die stacks sharing one package. A block may not leave its own stack.
    \end{tablenotes}
    \vspace{-0.05in}
    \caption{Benchmark configurations. Each configuration follows the form factor of the reference system it models, covering logic, memory, mobile, RF, networking, and accelerator designs.}
    \vspace{-0.22in}
    \label{tab:benchmark_setup}
\end{table*}

\subsection{Overview}
\label{sec:method_overview}

The proposed ThermoAgent is a closed-loop floorplanning framework in which an MLLM interprets spatial thermal feedback, while deterministic checks and thermal simulation keep every decision physically grounded. At exploration step $t$, the current floorplan $X_{t-1}$ and its simulated temperature field are converted into a multimodal observation $\mathcal{O}_{t-1}$. The MLLM proposes a move and states its thermal reasoning. After the resulting candidate is simulated, the measured outcome is compared with that reasoning and recorded in the search trace $\mathcal{H}$. Every $k$ exploration steps, informative episodes in $\mathcal{H}$ are distilled into a natural-language strategy library $\mathcal{L}$, which is supplied to later MLLM decisions. The framework is designed to 1) locate the spatial cause of a thermal problem from the full temperature field, 2)~keep design validity and thermal quality grounded in deterministic checks and simulation, and 3) turn search experience into explicit thermal knowledge that can be inspected and reused. ThermoAgent outputs the best valid floorplan $X^*$ and the strategy library $\mathcal{L}$.

\subsection{Spatial Thermal Observation}
\label{sec:field_interpretation}

A scalar thermal objective indicates the severity of a candidate but provides limited information about the spatial cause of that result. ThermoAgent therefore constructs an aligned multimodal observation from the simulator output. For each tier, the observation contains a power-density map, the block floorplan, and the corresponding temperature field in the same physical coordinate system. Block boundaries and identifiers are overlaid on the thermal view. High-power blocks on adjacent tiers are projected onto the current tier to expose vertical overlap. A stack-level view uses a shared temperature scale across tiers.

These aligned views expose the spatial evidence that a scalar score discards. The temperature view shows the location and extent of each hotspot. The block outlines and the projected high-power blocks of adjacent tiers expose lateral coupling within a tier and vertical coupling across tiers. The aligned power-density view separates hotspots driven by local power from hotspots caused by a poor path to the heat sink. Together, these cues locate the source of a thermal problem and suggest a suitable transformation.

\textbf{Visual--numerical separation.}
Images are used to represent spatial structure, while structured data provide numerical precision. The MLLM is therefore not required to estimate exact temperatures from image colors. A per-block table provides block identifiers, power, and thermal measurements, while the rendered views provide location, shape, overlap, and cross-tier context. This representation preserves the original spatial relationships without requiring a predefined set of handcrafted thermal features.

The resulting observation $\mathcal{O}_{t-1}$ serves as a thermal diagnosis for floorplan exploration. The MLLM interprets this diagnosis to choose the next move, while the thermal simulator remains the only source of temperature values.

\subsection{Diagnosis-Guided Exploration}
\label{sec:explore}

ThermoAgent explores the floorplan through a closed loop of hypothesis and verification. At each step, the MLLM proposes a move and states why it expects the move to help. The floorplanning engine realizes the proposal, deterministic checks enforce design validity, and the thermal simulator measures the outcome. The resulting trace $\mathcal{H}$ records both the proposal and its measured consequence.

\textbf{Proposal.}
At step $t$, the MLLM receives the current observation $\mathcal{O}_{t-1}$, the latest strategy library $\mathcal{L}$, and a compact summary of recent search history. The MLLM returns a move $a_t$ and a rationale $e_t$ that identifies the thermal problem being targeted. A move names one or more blocks and selects one of the four transformations in Section~\ref{sec:problem}: \emph{translation}, \emph{rotation}, \emph{reshaping}, or \emph{cross-tier move}. The MLLM also provides qualitative parameters. Translation uses a direction and step level in $\{\textit{small},\textit{medium},\textit{large}\}$ or a target region on a coarse grid. Reshaping specifies an elongation axis. A cross-tier move specifies the destination tier.

The floorplanning engine converts these qualitative parameters into geometry using fixed rules. Translation step levels correspond to predefined fractions of the die dimension, and a region target moves the block centroid toward the selected region. Reshaping changes the aspect ratio of a soft block while preserving its area. The MLLM therefore selects the target and spatial intent, while geometric realization remains deterministic.

\textbf{Validity checking.}
Every realized candidate $\tilde{X}_t$ is checked before thermal simulation. Candidates that overlap, leave the legal outline or assigned stack, or violate the interconnect constraint are returned to the MLLM with the detected violation. The MLLM may revise the proposal up to $R$ times without consuming a thermal simulation. If no valid realization is obtained, the search uses a random legal move. This screening allows the MLLM to propose substantial changes without spending the simulation budget on invalid layouts.

\textbf{Reasoned acceptance.}
A valid candidate is simulated and compared with the current state. Let
\begin{equation}
\Delta_t =
S(X_{t-1})-S(\tilde{X}_t),
\label{eq:thermal_improvement}
\end{equation}
where $S$ is the thermal score in Eq.~\ref{eq:score}. A candidate is accepted as the new current state if it improves on the current state, i.e., $\tilde{X}_t\succ X_{t-1}$ in Eq.~\ref{eq:improve}, which requires $\Delta_t>0$ under the peak condition. The MLLM also receives the before-and-after thermal views, the measured change, and its original rationale $e_t$. The MLLM explains the outcome and records whether the simulator result supports or contradicts the stated reasoning.

A candidate that does not improve on $X_{t-1}$ is degrading and is normally rejected. The MLLM may keep it only by opening an explicit temporary plan. The plan identifies the target block or blocks and the transformation that the degradation is intended to enable. Only one plan may be active at a time. During an active plan, subsequent moves remain on the specified blocks and transformation, while their geometric parameters may adapt to newly observed thermal feedback. A further degrading candidate is rejected and the current plan continues from the last accepted state.

Each plan is evaluated within an $h$-step horizon. The plan succeeds once the search reaches a state that improves on the state from which the plan began. If the horizon expires, ThermoAgent restores the saved pre-plan state and its stored temperature field. A plan also fails immediately if its required follow-up move cannot be realized legally after $R$ revisions. Failed plans cannot open nested plans.

\textbf{Anchored restart.}
ThermoAgent always retains the best floorplan $X^*$ and its simulated temperature field. $X^*$ is replaced by any candidate that satisfies the peak constraint in Eq.~\ref{eq:problem} and has a lower $S$ than $X^*$. If $X^*$ has not been replaced for $m$ consecutive exploration steps, the current state is reset to $X^*$. Any pending plan is cancelled, and the MLLM is informed that the current line of exploration has stalled. The next proposal is then asked to use a different transformation. We choose $m>h$ so that an active plan can complete before a stagnation restart is triggered. Restoring a previously evaluated state reuses its stored temperature field and does not require another simulation.

\textbf{Call structure.}
Each exploration step consumes exactly one thermal simulation after a new valid candidate has been obtained. Proposal revision may require additional MLLM calls. A restart or plan rollback can also require a new proposal because the current state has changed. These operations reuse previously simulated states whenever possible.

\subsection{Distilled Thermal Strategies}
\label{sec:accumulate}

The search trace $\mathcal{H}$ records tested thermal hypotheses. Each step contains the proposed move, its rationale, the simulator outcome, and the MLLM's explanation of that outcome. Plan episodes additionally record the intended follow-up and whether the plan succeeded. ThermoAgent converts this trace into thermal strategies that can be inspected and reused during later exploration.

\textbf{Evidence selection.}
Most search steps provide little new information. At distillation round $r$, ThermoAgent selects an evidence set $\mathcal{E}_r$ from the new entries in $\mathcal{H}$. The set contains the transitions with the largest score decrease $\Delta_t>0$, the transitions with the largest score increase $\Delta_t<0$, and all completed plan episodes. Transitions that raise the score are retained because they reveal plausible moves that failed. Cases in which the simulator contradicts the original rationale are particularly useful because they identify limits in the MLLM's thermal reasoning.

Each selected transition is represented by aligned before-and-after floorplans and temperature fields using the same color scale. Plan episodes are represented by the short sequence of states involved in the plan. The evidence also includes the original rationale, the measured outcome, and whether that outcome supported or contradicted the rationale.

\textbf{Strategy representation.}
The strategy library $\mathcal{L}$ is expressed in natural language with a consistent semantic structure. Each strategy describes \textbf{(1) condition}, the observed thermal pattern, \textbf{(2) context}, the relevant blocks or tiers, \textbf{(3) mechanism}, the inferred source of the thermal behavior, and \textbf{(4) response}, the move supported by the evidence. Each strategy also records the episodes that support or contradict it.

Natural language allows a strategy to retain qualifications that depend on stack structure, cooling conditions, or surrounding blocks. The evidence links keep each strategy traceable to simulator-verified episodes. The library therefore stores design knowledge together with the observations on which that knowledge is based.

\textbf{Revision.}
New evidence may strengthen, narrow, or contradict an existing strategy. Let $\mathcal{L}^{(r)}$ denote the library before distillation round $r$. ThermoAgent updates it as
\begin{equation}
\mathcal{L}^{(r+1)}
=
\mathrm{Revise}
\left(
\mathcal{L}^{(r)},\mathcal{E}_r
\right).
\label{eq:strategy_revision}
\end{equation}
Supported strategies are retained. Strategies that hold only under more specific conditions are narrowed. Strategies contradicted by new evidence are withdrawn with the conflicting evidence recorded. A new strategy is added when the current library does not adequately explain the selected episode. Earlier versions of the library are preserved so that its evolution remains inspectable.

\textbf{Reuse and verification.}
Within a search run, $\mathcal{L}$ is supplied to later proposal and outcome-interpretation calls as contextual knowledge. Its strategies guide the MLLM but do not constrain the search. Current simulator evidence takes precedence when it conflicts with an existing strategy. A library learned from earlier designs can also initialize exploration on a new design, where its strategies are treated as hypotheses and tested again.

This reuse makes each strategy operational and falsifiable. A proposal that relies on a strategy in the library produces new evidence for or against that strategy after simulation. Supporting and contradicting episodes thus accumulate over time, while strategies that fail under new conditions can be narrowed or withdrawn in a later revision.
\begin{table*}[t]
    \centering
    % \vspace{-0.28in}
    \resizebox{\textwidth}{!}{
    \renewcommand{\arraystretch}{0.84}
    \begin{tabular}{l|| ccc |cc| cccc |cccc}
        \toprule
        \multirow{2}{*}{\textbf{Configuration}} &
        \multicolumn{3}{c|}{\textbf{SA}} &
        \multicolumn{2}{c|}{\textbf{TACPAs}~\cite{zhang2025fast}} &
        \multicolumn{4}{c|}{\textbf{RLPlanner}~\cite{duan2024rlplanner}} &
        \multicolumn{4}{c}{\cellcolor{ours}\textbf{ThermoAgent (ours)}} \\
        \cmidrule(lr){2-4}\cmidrule(lr){5-6}\cmidrule(lr){7-10}\cmidrule(lr){11-14}
        & \textbf{$\boldsymbol{S}$@300} & \textbf{$\boldsymbol{T}_{\max}$ ($^\circ$C)} & \textbf{Time (min)} & \textbf{$\boldsymbol{S}$@300} & \textbf{$\boldsymbol{T}_{\max}$ ($^\circ$C)} & \textbf{$\boldsymbol{S}$ (final)$^\dagger$} & \textbf{$\boldsymbol{T}_{\max}$ ($^\circ$C)} & \textbf{Time (min)} & \textbf{Speedup} & \textbf{$\boldsymbol{S}$@30$^\star$} & \textbf{$\boldsymbol{T}_{\max}$ ($^\circ$C)} & \textbf{Time (min)} & \textbf{Speedup} \\
        \midrule\midrule
        \textbf{CMP} & 0.55 & 55.0 & 55.0 & 0.68 & 64.0 & 0.84 & 68.1 & 34.8 & 1.58$\times$ & \textbf{0.48} & \textbf{50.2} & \textbf{23.9} & \textbf{2.30$\times$} \\
        \textbf{GPU} & 0.58 & 57.8 & 69.1 & 0.72 & 66.9 & 1.03 & 75.1 & 37.2 & 1.86$\times$ & \textbf{0.49} & \textbf{50.0} & \textbf{25.3} & \textbf{2.74$\times$} \\
        \textbf{MEMSTACK} & 0.51 & 55.2 & 1150.5 & 0.68 & 61.6 & 1.73 & 83.2 & \textbf{78.2} & \textbf{14.71$\times$} & \textbf{0.39} & \textbf{41.9} & 125.3 & 9.18$\times$ \\
        \textbf{MOBILE} & 0.49 & 32.6 & 54.7 & 0.65 & 38.3 & 0.78 & 38.4 & 34.6 & 1.58$\times$ & \textbf{0.44} & \textbf{30.8} & \textbf{23.4} & \textbf{2.33$\times$} \\
        \textbf{RFMIX} & 0.52 & 39.2 & 22.2 & 0.69 & 46.6 & 0.88 & 49.9 & 29.5 & 0.75$\times$ & \textbf{0.50} & \textbf{38.1} & \textbf{20.2} & \textbf{1.10$\times$} \\
        \textbf{SWITCH} & 0.63 & 75.2 & 58.5 & 0.74 & 82.8 & 0.88 & 88.8 & 36.5 & 1.60$\times$ & \textbf{0.51} & \textbf{63.8} & \textbf{24.6} & \textbf{2.37$\times$} \\
        \textbf{SYSTOLIC} & 0.52 & 70.0 & 59.8 & 0.67 & 83.1 & 0.95 & 95.9 & 35.2 & 1.70$\times$ & \textbf{0.45} & \textbf{62.3} & \textbf{24.2} & \textbf{2.47$\times$} \\
        \bottomrule
    \end{tabular}}
    \begin{tablenotes}
    \scriptsize
       \item $^\star$ When the MLLM proposes a candidate identical to a floorplan that has already been simulated, the cached result is reused. The step is still consumed, so the number of thermal simulations is at most 30.
       \item $^\dagger$ RLPlanner~\cite{duan2024rlplanner} has a training stage, and the reported (\textbf{final}) result is obtained by inference after training. RLPlanner places the blocks sequentially from scratch instead of improving the initial floorplan, so $S$ exceeds 1 when its floorplan is hotter than the initial one.
    \end{tablenotes}
    \vspace{-0.05in}
    \caption{Overall results of ThermoAgent and the baselines on all 155 designs, averaged over the designs of each configuration. \textbf{$S$@$n$} is the thermal score after $n$ thermal simulations, \textbf{$T_{\max}$} is the peak temperature of the final floorplan, and \textbf{Time} is the wall-clock time per design. Speedup is compared with SA. The time of TACPAs~\cite{zhang2025fast} differs from that of SA by less than 2\%, so the two methods share the same time.}
    \vspace{0.2in}
    \label{tab:results}
\end{table*}

\section{Experimental Results}
\label{sec:exp}

% We evaluate ThermoAgent with three objectives. 1) \textbf{Floorplan quality and sample efficiency.} Section~\ref{sec:exp_overall} compares the thermal score and the number of simulations against baselines. 2) \textbf{Quality of thermal reasoning and strategies.} Section~\ref{sec:exp_strategy} checks whether the MLLM diagnoses and the distilled strategies agree with simulator evidence. 3) \textbf{Contribution of each component.} Section~\ref{sec:exp_ablation} removes the spatial observation and the distilled strategies one at a time.

\subsection{Experimental Setup}
\label{sec:exp_setup}

\textbf{Benchmarks.} TABLE~\ref{tab:benchmark_setup} summarizes the 155 synthetic 3D IC designs from seven system configurations. The designs cover 16 to 120 blocks, 2 to 12 tiers, die sizes from 3.5\,mm to 28\,mm, and total power from 1\,W to 479\,W. Each design has a fixed stack configuration, blocks with predefined geometry and power, and a block-level communication graph $G$. To estimate the size of the design space, we count grid-aligned positions, accessible tiers, and legal orientations for each block and multiply over all blocks. This discrete upper bound ignores overlap and soft-block reshaping, and it still ranges from $10^{62}$ to $10^{456}$ floorplans (median $10^{107}$).

\textbf{Evaluation setup.} We use 3D-ICE~4.0~\cite{sridhar2014ice} for steady-state simulation. 
Each die is discretized into square grid cells with a side of 100, 200, or 250\,$\mu$m depending on the design, giving $35\times35$ to $140\times140$ cells per layer and about 11,000 to 448,000 thermal nodes per design.
We compute $T_{\max}$, $r_{\mathrm{hot}}$, $\sigma_T$, and the thermal score $S$ as defined in Section~\ref{sec:problem}, with weights $w_1=0.7$ and $w_2=w_3=0.15$ and ambient temperature $T_{\mathrm{amb}}=27\,^\circ$C. The validity constraints and the four transformations follow Section~\ref{sec:problem}. The interconnect cost $W(X)$ is the block-center half-perimeter wirelength plus a vertical-distance term for cross-tier connections, with vertical weight $\gamma_z=1$. All nets are two-pin and unit-weighted. The interconnect bound is $\epsilon=10\%$. \looseness=-1

\textbf{MLLM configuration.} We use Claude Haiku~5.5 as the MLLM. The retry cap is $R=3$, the plan horizon $h=3$, the restart patience $m=5$, and the distillation period $k=3$.

\textbf{Baselines.} We compare ThermoAgent with three representative baselines. 1) \textbf{SA} represents the classical simulation-driven floorplanners~\cite{cong2004thermal,shanthi2025multi}. 2) \textbf{TACPAs}~\cite{zhang2025fast} is an SA-based method that that evaluates additional candidates with a learned thermal surrogate. 3) \textbf{RLPlanner}~\cite{duan2024rlplanner} learns a placement policy from a scalar thermal reward. SA and TACPAs share the transformations, validity constraints, and thermal simulator of ThermoAgent. RLPlanner, after training, places the blocks sequentially from scratch instead of transforming the initial floorplan, so it does not use the four transformations. TACPAs and RLPlanner were proposed for 2.5D packages, where chiplets are placed side by side. We re-implement both methods and extend them to 3D vertically stacked tiers, keeping the rest unchanged. The fast thermal models inside the two methods are kept as proposed. All ground-truth thermal simulations, including those used for training and calibration, use the same 3D-ICE setup.

\textbf{Protocol.} SA and TACPAs each receive a budget of 300 thermal simulations per design, including 20 warmup simulations that calibrate the initial annealing temperature. RLPlanner runs \#Tiers thermal simulations to calibrate its training data, and one more at inference time. ThermoAgent receives $B=30$ steps. A step that repeats an already simulated floorplan reuses the cached result, so ThermoAgent runs at most 30 thermal simulations. The wall-clock time includes all MLLM calls for ThermoAgent and the training stage for RLPlanner, which runs on the same server. All experiments run with Python~3.10 and 3D-ICE~4.0 on a server with an AMD EPYC~7313 processor (16 cores, 32 threads) and 251\,GB RAM, and each thermal simulation uses one CPU thread.

\begin{figure}[t]
    \centering
    % \vspace{-0.08in}
    \includegraphics[width=1\linewidth]{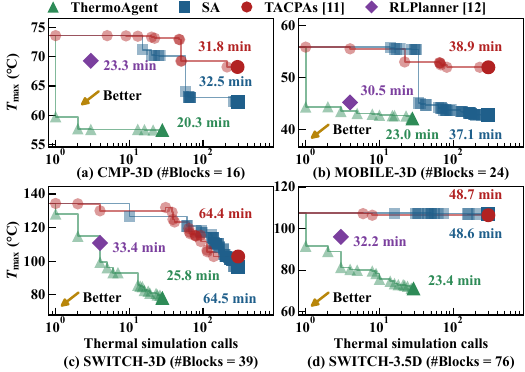}
    \vspace{-0.25in}
    % \caption{Best $T_{\max}$ versus thermal simulation calls on four designs: (a) CMP-3D, (b) MOBILE-3D, (c) SWITCH-3D, (d) SWITCH-3.5D. The number next to each curve is the total wall-clock time of the method. ThermoAgent reaches the lowest $T_{\max}$ on all four designs in the shortest time, with far fewer simulation calls than SA and TACPAs.}
    \caption{Best $T_{\max}$ versus thermal simulation calls on four designs: (a) CMP-3D, (b) MOBILE-3D, (c) SWITCH-3D, (d) SWITCH-3.5D. The number next to each curve is the total wall-clock time of the method. The time of ThermoAgent includes the calling and waiting time of the MLLM, the time of RLPlanner~\cite{duan2024rlplanner} includes its training, and the time of SA and TACPAs~\cite{zhang2025fast} is dominated by thermal simulation. ThermoAgent reaches the lowest $T_{\max}$ on all four designs in the shortest time.}
    % \vspace{-0.25in}
    \label{fig:cases}
\end{figure}

% \vspace{-0.05in}
\subsection{Overall Floorplanning Results\vspace{-0.05in}}
\label{sec:exp_overall}

\begin{figure*}[ht]
    \centering
    \vspace{-0.3in}
    \includegraphics[width=1\linewidth]{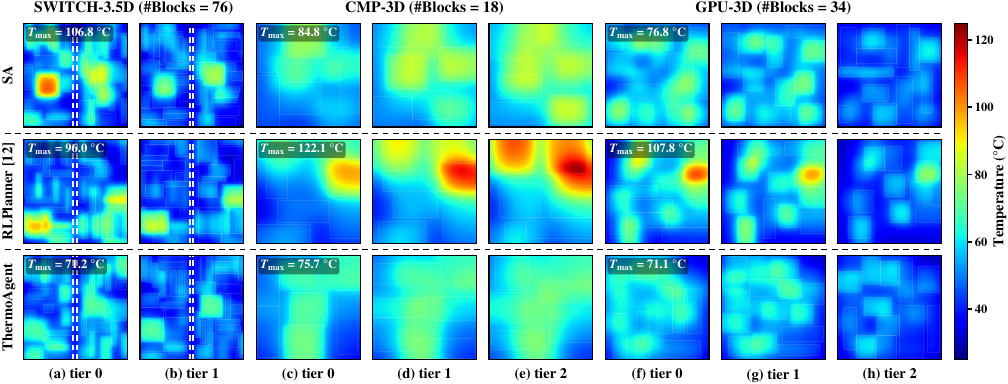}
    \vspace{-0.22in}
    \caption{Temperature fields of the final floorplans from SA, RLPlanner~\cite{duan2024rlplanner}, and ThermoAgent on three designs: SWITCH-3.5D in (a)--(b), CMP-3D in (c)--(e), and GPU-3D in (f)--(h). Each panel shows one tier, and $T_{\max}$ is the peak temperature of the whole design. All panels share one color scale. The dashed lines in (a)--(b) separate the two die stacks. ThermoAgent shows no hotspot column across tiers.}
    \vspace{-0.2in}
    \label{fig:results}
\end{figure*}

\textbf{Thermal quality and sample efficiency.} TABLE~\ref{tab:results} shows that ThermoAgent achieves the lowest thermal score and the lowest peak temperature on all seven configurations, with one tenth of the simulation budget of SA. SA is the strongest baseline, and both TACPAs~\cite{zhang2025fast} and RLPlanner~\cite{duan2024rlplanner} are weaker than SA on every configuration. The gain over SA is largest on MEMSTACK, the tallest stack with 9 to 12 tiers, where the score drops from 0.51 to 0.39 and $T_{\max}$ from 55.2 to 41.9\,$^\circ$C. This suggests that spatial diagnosis helps most when hotspots are driven by vertical coupling across many tiers. Fig.~\ref{fig:cases} plots the best $T_{\max}$ against the number of simulations on representative designs from different configurations. The curve of ThermoAgent consistently lies closest to the lower-left corner and dominates every baseline in the trade-off between simulation cost and thermal quality. Under the same simulation budget, ThermoAgent always reaches a lower $T_{\max}$. Fig.~\ref{fig:cases}(c) and (d) further compare SWITCH designs with a 3D structure and a 3.5D structure, where two die stacks share one package. On the 3.5D design, SA and TACPAs~\cite{zhang2025fast} make almost no progress over 300 simulations and remain trapped in a local optimum, while ThermoAgent keeps lowering $T_{\max}$. Thermal simulation is the main cost of floorplan exploration, so this sample efficiency determines how good a floorplan can be reached within a given budget. Diagnosis-guided moves thus use each simulation far more effectively than random moves.

\textbf{Runtime.} TABLE~\ref{tab:results} also shows that ThermoAgent is the fastest method on six of the seven configurations. The time of SA and TACPAs~\cite{zhang2025fast} grows with their number of simulations, so ThermoAgent is faster on every configuration, even though its time includes all MLLM calls. The time of RLPlanner~\cite{duan2024rlplanner} is dominated by training and is almost independent of the simulation cost. RLPlanner~\cite{duan2024rlplanner} is therefore faster than ThermoAgent only on MEMSTACK, where a simulation of 9 to 12 tiers is the most expensive and it runs fewer simulations. However, its floorplans on MEMSTACK are hotter than the initial ones, so this runtime advantage has no practical value.

% \textbf{Gains across design configurations.} The gain over SA is largest on MEMSTACK and SWITCH. On MEMSTACK, the tallest stack with 9 to 12 tiers, ThermoAgent reaches a score of 0.39 compared with 0.51, lowers $T_{\max}$ from 55.2 to 41.9\,$^\circ$C, and is 9.18$\times$ faster. On SWITCH, the configuration with the highest power, the score drops from 0.63 to 0.51 and $T_{\max}$ from 75.2 to 63.8\,$^\circ$C. The gain is smallest on RFMIX, with a score of 0.50 compared with 0.52. This trend may indicate that spatial diagnosis helps most when hotspots are pronounced or driven by vertical coupling across many tiers.

\textbf{Case study.} Fig.~\ref{fig:results} compares the temperature fields of the final floorplans on three designs, which cover two and three tiers as well as one and two die stacks. SWITCH-3.5D has two die stacks with two tiers, while CMP-3D and GPU-3D have a single stack with three tiers. In the floorplans of SA and RLPlanner~\cite{duan2024rlplanner}, hotspots appear at the same location on adjacent tiers and form hotspot columns across the stack. On CMP-3D and GPU-3D, the hotspot of RLPlanner~\cite{duan2024rlplanner} is visible on all three tiers. The floorplans of ThermoAgent show no such column on any design, and the heat is spread within each tier and across tiers. ThermoAgent thus removes the vertical coupling that a scalar score cannot localize.
% After 30 agent calls, $T_{\max}$ reaches 85.5\,$^\circ$C.

\subsection{Thermal Reasoning and Strategy Quality}
\label{sec:exp_strategy}

\textbf{Reasoning quality.} We first check whether the MLLM really diagnoses the thermal cause. In 90.1\% of the proposals, the targeted block lies inside the hotspot region. The MLLM's judgment of each outcome also agrees with the simulator in 94\% of the supported steps and 93\% of the contradicted steps. The moves therefore come from diagnosis, not from chance.

\textbf{Strategy quality.} We then check whether the distilled strategies are grounded in simulation. A design ends with 5.5 strategies on average, each linked to 6.7 simulated episodes, and 76.5\% of the strategies are narrowed or withdrawn by later evidence. The strategy with the most evidence reads: \emph{``Do not expect a single swap, single relocation or small in-tier shift of one block to lower the maximum.''} The knowledge is therefore accumulated from verified outcomes and readable by designers.

\subsection{Ablation Studies}
\label{sec:exp_ablation}

\begin{figure}[t]
    \centering   \includegraphics[width=1\linewidth]{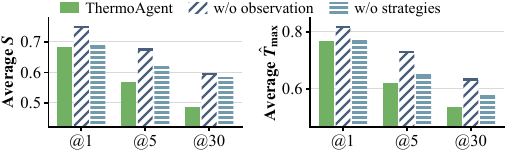}
    \vspace{-0.22in}
    \caption{Ablation of ThermoAgent on 15 designs covering all seven configurations. Average $S$ (left) and average $\hat{T}_{\max}$ (right) after 1, 5, and 30 ThermoAgent steps. Removing the spatial observation hurts the most.}
    \vspace{-0.22in}
    \label{fig:ablation}
\end{figure}

We conduct ablation studies on the key components of ThermoAgent, as shown in Fig.~\ref{fig:ablation}. Due to the cost of MLLM-guided exploration, the ablation is performed on a representative subset of 15 designs, about 10\% of the benchmark, randomly sampled to cover all seven configurations. $\hat{T}_{\max}$ denotes the peak temperature rise normalized by that of the initial floorplan. 1) \textbf{w/o observation} gives the MLLM only the scalar metrics instead of the aligned views and the per-block table. 2) \textbf{w/o strategies} disables distillation, so the MLLM only sees the recent search history.

Without the spatial observation, the average $S$ after 30 steps rises from 0.486 to 0.595 and the average $\hat{T}_{\max}$ from 0.536 to 0.633, and the gap already appears at the first step, before any strategy is distilled. Without the distilled strategies, the average $S$ after 30 steps rises to 0.581, and the gap grows from 0.003 at the first step to 0.095 at the last step. Since all variants use the same MLLM, the gain of ThermoAgent comes from both the spatial observation and the distilled strategies, not from the MLLM alone.
% \section{Conclusion}

% In this work, we present ThermoAgent, a multimodal LLM-guided framework for thermal-aware 3D floorplanning that makes full use of the simulated temperature field. ThermoAgent builds a spatial thermal observation that presents aligned floorplan, power, and temperature maps to an MLLM. Through diagnosis-guided exploration, the MLLM proposes targeted moves, and deterministic checks and the thermal simulator verify them. The verified outcomes are distilled into thermal strategies, which form an inspectable record of the thermal knowledge discovered during search. On 155 designs from seven configurations, ThermoAgent reaches a lower score with 30 simulations than SA with 300, and needs 11.5$\times$ to 18.8$\times$ fewer simulations to match SA. ThermoAgent also reduces peak temperature by up to 15.3\,K, compared with 13.1\,K for the strongest baseline.

\section{Conclusion}

In this work, we present ThermoAgent, a multimodal LLM-guided framework for thermal-aware 3D floorplanning that makes full use of the simulated temperature field. ThermoAgent builds a spatial thermal observation that presents aligned floorplan, power, and temperature maps to an MLLM. Through diagnosis-guided exploration, the MLLM proposes targeted moves, and deterministic checks and the thermal simulator verify them. The verified outcomes are distilled into thermal strategies, which form an inspectable record of the thermal knowledge discovered during search. On 155 designs from seven system configurations, ThermoAgent outperforms all baselines in both thermal score and peak temperature with only 30 simulations, and is up to 9.2$\times$ faster than SA in end-to-end wall-clock time.

\section*{Content Generated by AI}
\vspace{-.05in}
% Claude Fable-5.2 assisted with prose, derivation organization, schematics, and tables from recorded simulation data. The authors take responsibility for the final results.

Claude assisted with prose editing, preparation of tables, and code generation, primarily in Section~\ref{sec:exp}. The authors reviewed all AI-assisted content and take full responsibility for the final work.

% \newpage
\bibliographystyle{IEEEtran}
\bibliography{references_1, references_2, references_3}
\end{document}